\documentclass[12pt]{article}

\IfFileExists{sbc-template.sty}{\usepackage{sbc-template}}{%
  \usepackage[a4paper,margin=3cm]{geometry}%
  \typeout{WARNING: sbc-template.sty not found; download the SBC template before submission}%
  \providecommand{\address}[1]{\date{##1}}}

\usepackage[utf8]{inputenc}
\usepackage[T1]{fontenc}
\usepackage{graphicx,url,amsmath,amssymb,booktabs,xcolor}
\usepackage[hidelinks]{hyperref}

\input{numbers.tex}
\input{numbers_channel.tex}

\newcommand{\figfile}[2]{\IfFileExists{figures/#1}{\includegraphics[width=#2]{figures/#1}}%
  {\fbox{\parbox{#2}{\centering\vspace{2em}missing figures/\detokenize{#1}\vspace{2em}}}}}
\newcommand{\opA}{Operator~A}
\newcommand{\opB}{Operator~B}
\newcommand{\opC}{Operator~C}
\newcommand{\VThree}{$V_3$}
\newcommand{\VFour}{$V_4$}

\title{Hearing Is Not Verifying: Bounding Remote ID Position Checks from Existing Cell Sites} 

\author{Flavio L. S. Souza\inst{1,3}, Antonia Mayara de A. da Silva\inst{2}, André Luiz Elias Melo\inst{1},  
\\Lourenço Alves Pereira Junior\inst{1}, Andrei Gurtov\inst{3}}%, Carlos H. C. Ribeiro\inst{1}

\address{Instituto Tecnológico de Aeronáutica (ITA), São José dos Campos -- SP -- Brasil
\nextinstitute
    Universidade Federal do Ceará (UFC) -- Fortaleza -- CE -- Brasil
\nextinstitute
    Linköping University (LiU), Linköping -- Ös -- Sweden
    \email{\{flavio.souza, andre.melo\}@ga.ita.br, mayaraalmeida@alu.ufc.br,}  
    \email{\{ljr, carlos\}@ita.br, andrei.gurtov@liu.se}
}

\begin{document}
\maketitle

\begin{abstract}
Remote ID requires every uncrewed aircraft (UA) to broadcast its own position, and DRIP authenticates who sent it. However, nothing checks whether the position is true. Passive Remote ID receivers installed at the cell sites around a venue would hear most broadcasts. We ask whether hearing is enough to verify. Rather than build a verifier, we derive a Cramér–Rao condition that, to first order, any signal-strength verifier must meet to detect a 100 m position lie. We evaluate it by simulation along 89 real flights of 20 UAs at the 2025 São Paulo Grand Prix, against the 109 licensed sites of three mobile operators. In simulation, receivers at the pooled sites hear the UAs during 99\% of the flight time. Nevertheless, the condition holds on average for only 66\%, and for 10 of the 20 UAs during less than half of it. No single operator suffices (55\%, 4\%, 0\%). Geometry, not receiver sensitivity, sets the ceiling. Even if every licensed site heard the UA, no flight whose third-nearest site lies beyond 427 m is verifiable for half of its time. Position checks from existing sites therefore require operators to pool them.

\end{abstract}

% Section budget (14 pages): 1 Intro 1.5 | 2 Background & threat model 1.5 | 3 Related work 1.5 |
% 4 Data and method 3.0 | 5 Results 4.0 | 6 Discussion & limitations 1.5 | 7 Conclusion 0.5 | refs ~1
\section{Introduction}\label{sec:intro}
\begin{figure}[!h]
    \centering
    \includegraphics[scale=0.2]{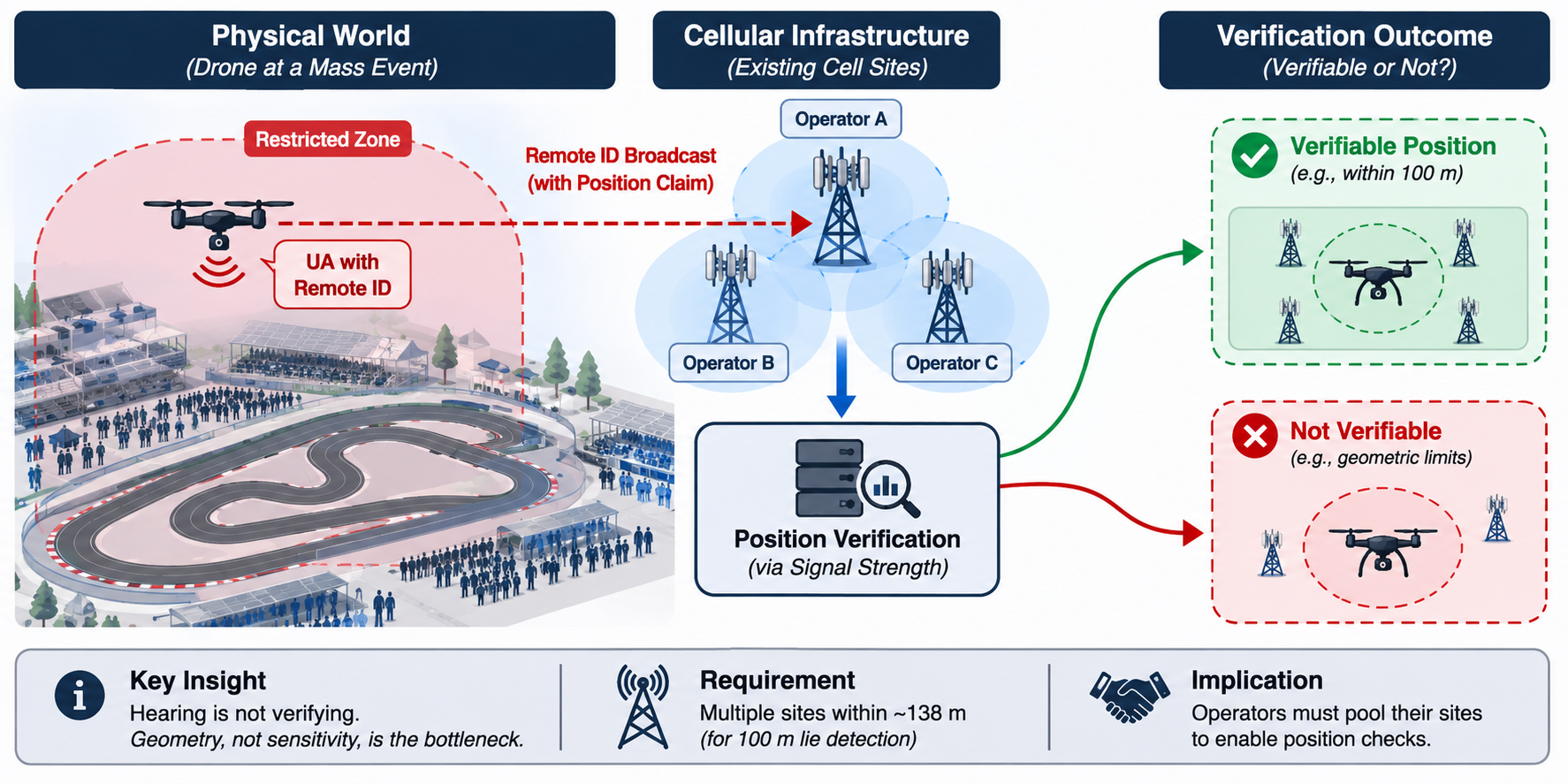} 
    \caption{Remote ID Verification at Mass Events}
    \label{fig:case}
\end{figure}

Remote ID turns every uncrewed aircraft (UA) into a broadcaster of its own position. Regulators require UAs to transmit their identity and position~\cite{faa2021remoteid,eu2019945,astm2022f3411}. Anyone can listen, but nobody can tell whether the position is true. The Drone Remote ID Protocol (DRIP) proves \emph{who} sent a message. Whether the content is true is a separate question that DRIP cannot address \cite{rfc9575}. A UA that claims to be outside a
restricted zone while flying inside it looks exactly like an honest one, which matters most at large public events, as illustrated in Figure \ref{fig:case}.

The DRIP requirements anticipate the remedy: independent reports of the aircraft's location~\cite{rfc9153}, and the cell sites licensed around any urban venue look like an intuitive source, as they have power, backhaul, and height, and their positions are public. A passive Remote ID receiver mounted at a site would reuse its mast, power, and backhaul. The operator's cellular radios cannot receive the broadcast, which uses Bluetooth and Wi-Fi. The obvious assumption is that if these sites hear a UA, they can check where it is. This assumption is wrong. Hearing takes one site within range. However, checking a position from signal strength requires
other sites around it to be close. In our simulation of the 2025 São Paulo Grand Prix, receivers at one operator's sites would hear the UAs during \ds{obs_k1_opB_R200_pct} of the flight time, yet the condition for checking their position to within 100 m holds during only \ds{V3_D100_opB_R200_pct}.

Measuring what receivers at existing sites could verify is hard. Additionally, the sites belong to competing operators that cover the area unevenly. Moreover, nobody has measured Remote ID reception at a cell site. Prior proposals avoid the first problem by placing their own receivers \cite{keizer2024ghostbuster,hoffer2024extended,moskowitz2026crowd}. None asks what receivers at the existing sites could check.

Our key insight is that site geometry sets verifiability, and that it can be bounded without measuring the channel. Instead of building a verifier, we ask whether the received signals carry enough information for \emph{any} verifier to detect a lie of 100~m. The Cram\'er--Rao condition, this is answered at every instant. 
Where it fails, to first order, some lie escapes every test with probability above 0.8 at a 1\% false-alarm rate.
%Where it fails, to first order, some lie escapes every test with probability above 0.8. 
The channel enters through a single ratio, $b\propto\eta/\sigma$, and the condition reduces to how many sites lie how close around the UA. We evaluate it along \ds{n_sessions} flights of \ds{n_serials} UAs logged at the Grand Prix, against the licensed sites of the three mobile operators, with hypotheses fixed before the simulations.

At a reference implied range of 200 m, receivers at the sites of all operators together would hear the UAs during \ds{obs_k1_consortium_R200_pct} of the flight time. The condition, however, holds during only \ds{V3_D100_consortium_R200_pct} of it on average, and \ds{desc_n_drones_v3_below_0_5} of the \ds{n_serials} UAs are verifiable for less than half of their flight time: \emph{hearing is not verifying}. No operator suffices alone, the best it verifies \ds{V3_D100_opA_R200_pct}, the other two \ds{V3_D100_opB_R200_pct} and \ds{V3_D100_opC_R200_pct}. \emph{Geometry, not sensitivity, sets the ceiling}. A longer range helps only where several sites already surround the UA, and even if every licensed site heard it, no flight whose third-nearest site lies beyond \ds{mech_R1000_max_d3_verifiable_all}~m is verifiable for even half of its time. 
%These fractions serve as upper limits for any verification based on signal strength, but they are, in fact, position verifications within existing infrastructure. 
Because the condition is necessary but not sufficient, these fractions are ceilings for verifiers that check each sample from the links they hear, not measured detection rates.
To check positions, operators need to pool their sites and add new receivers where the sites leave gaps. We
contribute:
\begin{itemize}
  \item a formulation of verifiability from existing sites, with a necessary condition tied to the detectability of any lie and a closed-form verification radius;
  \item an evaluation on real traffic and real sites, with pre-registered hypotheses, that quantifies the gap between hearing and verifying and the need for cooperation between operators;
  \item an explanation of where and why verification fails, and an open artifact that traces every number to a frozen output. 
\end{itemize}
\section{Motivation and Threat Model}\label{sec:background}\label{sec:motivation}
The U.S.\ rule requires the broadcast to include the position of the aircraft and of its control station~\cite{faa2021remoteid}. ASTM F3411 specifies its formats over Bluetooth and Wi-Fi~\cite{astm2022f3411}, and the European Union imposes a comparable requirement \cite{eu2019945}. DJI drones also broadcast DroneID, a proprietary
message with the positions of the UA and of its operator that anyone can read with inexpensive hardware \cite{schiller2023droneid}. Our logs contain both kinds. For our purposes they are equivalent, since the UA fills in its own position. Work on trusting these broadcasts has focused on \emph{who} sent them. DRIP sets out requirements \cite{rfc9153} and authenticates broadcasts \cite{rfc9575}. A recent survey reviews Remote ID security \cite{wang2026survey}. None of this establishes \emph{where} the UA is. We ask whether the sites to host the receivers for the independent location reports that DRIP anticipates \cite[\S3.4]{rfc9153} already exist. Two answers to this question look obvious (both are wrong):

\begin{enumerate}
    \item \textbf{``If the sites hear the UA, they can check it.''} Hearing a broadcast takes one site within range. Checking where it came from takes several sites around the transmitter and close to it. Signal strength indicates only distance, and less precisely the farther the transmitter is. Take \opB\ at an implied range of 200 m. In simulation, at least one of its sites hears the UAs during \ds{obs_k1_opB_R200_pct} of the flight time, and at least three during \ds{obs_k3_opB_R200_pct}, yet the declared position can be checked to within 100~m during only \ds{V3_D100_opB_R200_pct}: its sites are too far from the UAs to surround them. During the rest of the time, to first order, some lie of 100~m escapes even the best possible test with probability above 0.8.
    
    \item \textbf{``One operator's sites are enough.''} An operator could equip its own sites without coordinating with anyone. However, even the best operator, \opA, verifies \ds{V3_D100_opA_R200_pct} of the flight time at the same range, against \ds{V3_D100_consortium_R200_pct} for the three together, and \opC\ verifies \ds{V3_D100_opC_R200_pct}.
\end{enumerate}

We located this work with TopVenues~\cite{barbieri2026topvenues} across 34 security and networking venues (2019--2026).

The closest research is ADS-B, in which aircraft also broadcast self-reported positions. Ground sensors can verify these claims~\cite{strohmeier2015lightweight}, also when crowdsourced, provided at least three benign sensors observe the airspace~\cite{jansen2021trust}. Learning-based detectors flag messages from their content~\cite{gurtov2026deep}. Darabseh and P\"opper treat sensor coverage as a security property and optimize placement \cite{darabseh2022placement}. %For us, placement is fixed by an infrastructure we do not control.

Integrated sensing and communication turns base stations into sensors. Recent systems track UAs from  the sensing data of commercial 5G-Advanced base stations~\cite{meng2026needle} or from 5G NR signals~\cite{yang2026lasen}. They sense the airframe without relying on its declaration, but need operator-specific processing. A passive receiver of the UA's own broadcast, added to a site, is a cheaper complement that needs no change to the operator's radio network. Its value, we show, depends on cooperation between operators.

Air-to-Ground (A2G) campaigns measure links towards terminals near the ground. The one campaign towards an elevated base-station array we found fits no path-loss model~\cite{ColpaertCVP24}. The Cram\'er--Rao bound for RSS localization is classical \cite{patwari2003relative}. We use it not to design an estimator, but as a necessary condition that any verifier must meet along real trajectories.

Few works check Remote ID positions against reception physics, as also indicated in Table~\ref{tab:positioning}. GhostBuster assumes a known transmit power \cite{keizer2024ghostbuster}; H{\o}ffer et al.\ localize only inside the convex hull of their mesh \cite{hoffer2024extended}; the crowd-sourced Remote ID draft needs time of arrival at three or more finders \cite{moskowitz2026crowd}; and Webb et al.\ work in simulation \cite{webb2026spoofing}. All place receivers at will and evaluate a detector. None asks how much of the real traffic receivers at a region's existing sites could check at all. That denominator is our question.

\begin{table}[h!]
  \centering\small
  \caption{Related work on Remote ID position verification}
  \label{tab:positioning}
  \setlength{\tabcolsep}{4pt}
  \begin{tabular}{lllll}
    \toprule
    Work & Receivers & Signal & Traffic & Verifiable share?\\
    \midrule
    \cite{keizer2024ghostbuster} & random observers & RSS & test field & no\\
    \cite{hoffer2024extended} & dedicated mesh & RSSI & controlled trial & no\\
    \cite{moskowitz2026crowd} & volunteer finders & ToA & --- & no\\
    \cite{webb2026spoofing} & other aircraft & RSS & simulated & no\\
    This work & receivers at licensed cell sites & RSS (bound) & mass event & yes\\
    \bottomrule
  \end{tabular}
\end{table}

\subsection{Threat model}\label{sec:threat}
The adversary flies a UA at $\mathbf{p}$ during the event and broadcasts a false horizontal position $\mathbf{q}=\mathbf{p}-\boldsymbol\delta$, for instance, to appear outside a restricted area while flying inside it. Its messages may be correctly authenticated. It either transmits at a known, fixed power, or adds an unknown constant offset to its power to mask the lie. One passive Remote ID receiver, added at each licensed site at height $h_j$ with its own omnidirectional antenna, whose known gain pattern the verifier folds into $\mu_j$, reports the RSS of the broadcasts it hears on the A2G link.

A verifier uses the receivers of one operator or pools those of all operators (the \emph{consortium}). Receivers and their reports are trusted, and the verifier knows the channel parameters. It must detect any lie of size $\lVert\boldsymbol\delta\rVert\ge D$ at a false-alarm rate $P_FA = 0.01$ per message. During the event the airspace around the circuit is reserved, and the few authorized UA operations are subject to restrictions issued by DECEA for the event, one of which involves a distance of 100~m; we therefore take $D=100$~m.

We exclude, out of scope, per-message adaptive power, directional antennas and colluding transmitters; jamming or compromise of the receivers; falsified altitude; timing-based verification, which needs synchronized receivers; and the design of a practical estimator, since we bound what any estimator could achieve.

\section{System Model and Verifiability Bound}\label{sec:method}

The model takes three inputs: the UA tracks, the scenario sites (one operator or the consortium), and an implied reception range $R$. For each sample, it returns the set of sites that \emph{hear} the broadcast and a lower bound $\sigma_h$ on how precisely any verifier can locate the UA from the RSS of those links. Two results are produced. Where $\sigma_h$ exceeds the resolution $D$, to first order some lie of size $D$ escapes every test. And $\sigma_h\le D$ requires at least three sites within a radius that the channel fixes, not the range.

Let $\mathbf{p}_t=(x_t,y_t,z_t)$ be the UA position at sample $t$, and $\mathbf{s}_j=(x_j,y_j,h_j)$ the receiver at site $j$, at antenna height $h_j$ licensed for that site. We write $\boldsymbol{\Delta}_j(t)=(x_t-x_j,\,y_t-y_j)^\top$ for the horizontal offset and $d_j(t)=\lVert\mathbf{p}_t-\mathbf{s}_j\rVert$ for the 3-D distance. The received power follows the log-distance model~\cite{rappaport2002wireless},

\begin{equation}\label{eq:mean}
  P_j(t) = \mu_j(\mathbf{p}_t) + X_j(t),\qquad \mu_j(\mathbf{p}_t) = P_T - L_0 - 10\,\eta\log_{10}d_j(t),
\end{equation}

where $P_T$ is the Effective Isotropic Radiated Power (EIRP), $L_0$ the loss at 1~m, $\eta$ the path-loss exponent, and $X_j(t)\sim\mathcal{N}(0,\sigma^2)$ log-normal shadowing, independent across links and samples \cite{rappaport2002wireless}. No decorrelation distance for shadowing has been measured on these links. A receiver hears a message if $P_j(t)\ge\gamma$. Rather than guessing a sensitivity $\gamma$, we parameterize it by the \emph{implied range} $R$, the distance at which the mean power equals the sensitivity: $\mu(R)=\gamma$. From \eqref{eq:mean},

\begin{equation}\label{eq:heard}
  \Pr\{\text{heard}\mid d\} = Q\!\left(\frac{10\,\eta\log_{10}(d/R)}{\sigma}\right) = Q\big(b\ln(d/R)\big),
  \qquad b=\frac{10\,\eta}{\sigma\ln 10},
\end{equation}

where $Q$ is the Gaussian tail function, so that $\Pr\{\text{heard}\mid R\}=1/2$. We sweep $R\in\{100,200,300,500,750,1000\}$~m. The same $b$ scales the Fisher information~\eqref{eq:fim}, so the channel enters every result only through $b$ and $R$. 

For the reference channel, we declare, not fit, $\eta=2.2$ and $\sigma=6$~dB ($b=\ds{b_ref}$). Low-altitude A2G campaigns report path-loss exponents from 1.27 to 2.20~\cite{MaDWZXWPZ25,MoroTSRM22} and shadowing deviations from 3.5 to 6.9~dB~\cite{MaDWZXWPZ25,ErkekBHEGC22}, always towards a terminal near the ground and partly in cellular bands rather than at the 2.4 GHz of Remote ID. We found no measurements of the link we model, from a UA to a receiver on a cell site, so we vary $b$.

Sites farther than $r_{\max}=1$~km from the UA are not simulated, so results are complete for $R\le R^\star\approx\ds{inv_max_untruncated_range_at_configured_r_max_m}$~m and lower bounds above\footnote{A site beyond $r_{\max}$ is heard with probability at most $\epsilon=0.01$ when $R\le R^\star=r_{\max}\,e^{-Q^{-1}(\epsilon)/b}$, by~\eqref{eq:heard}.}. As long as observability, let $S_t$ be the set of sites that hear sample $t$, and $w_t=\min(t_{+}-t,\,60\,\mathrm{s})$ the time it represents, with $t_{+}$ the next sample of the flight (the last takes the median interval). The observable fraction of flight $s$ at level $k$ is the weighted share

\begin{equation}\label{eq:obs}
  O_k(s) = \textstyle\sum_{t\in s} w_t\,\mathbf{1}\{|S_t|\ge k\}\big/\sum_{t\in s} w_t .
\end{equation}

\subsection{Verifiability bound}\label{sec:bound}
A verifier compares the declared position with what the RSS of the heard links implies. No unbiased estimator locates the transmitter more precisely than the Cram\'er--Rao bound (CRB) \cite{kay1993fundamentals}. Under \eqref{eq:mean}, the Fisher information about the horizontal position $\boldsymbol\theta=(x,y)$ from the links in $S_t$ is

\begin{equation}\label{eq:fim}
  \mathbf{J}(\boldsymbol\theta) = \frac{1}{\sigma^2}\sum_{j\in S_t}\nabla_{\boldsymbol\theta}\mu_j\,\nabla_{\boldsymbol\theta}\mu_j^\top
  = b^2\sum_{j\in S_t}\frac{\boldsymbol{\Delta}_j\boldsymbol{\Delta}_j^\top}{d_j^4},
\end{equation}

with $b$ as in~\eqref{eq:heard}, because $\nabla_{\boldsymbol\theta}\mu_j=-\tfrac{10\eta}{\ln 10}\,\boldsymbol\Delta_j/d_j^2$. This is the RSS Fisher information of Patwari et al.~\cite{patwari2003relative} for one unknown transmitter.

The bound on the horizontal RMS error is $\sigma_h(t)=\sqrt{\operatorname{tr}\mathbf{J}^{-1}}$. If the transmit power is unknown, $P_T$ is a nuisance parameter ($\partial\mu_j/\partial P_T=1$), and $\sigma_h$ comes from the Schur complement $\mathbf{J}_{\rm eff}=\mathbf{J}-\mathbf{j}_{\theta P}\mathbf{j}_{\theta P}^\top/j_{PP}$ of the $3\times3$ Fisher matrix~\cite{kay1993fundamentals}. A sample is \emph{verifiable} at level $\ell\in\{3,4\}$ and resolution $D$ if

\begin{equation}\label{eq:ver}
  V_\ell(t)=\mathbf{1}\{|S_t|\ge \ell\}\;\mathbf{1}\{\sigma_h^{(\ell)}(t)\le D\},
\end{equation}

where $\sigma_h^{(3)}$ assumes a known $P_T$ and $\sigma_h^{(4)}$ does not ($\sigma_h=\infty$ for a singular or ill-conditioned $\mathbf{J}$, e.g.\ collinear sites). $V_3(s)$ and $V_4(s)$ are time-weighted as in~\eqref{eq:obs}. 

From the bound to a spoofing test. The CRB imposes restrictions on estimators. However, a verifier does not need to estimate the position; it suffices to check whether the declared position is consistent with the RSS. Suppose the UA declares $\mathbf{q}$ while it is at $\mathbf{p}=\mathbf{q}+\boldsymbol\delta$.
Over the heard links, the residuals $r_j=P_j-\mu_j(\mathbf{q})$ are $\mathcal{N}(0,\sigma^2)$ if the UA is honest and, to first order in $\boldsymbol\delta$. They have mean $\nabla\mu_j^\top\boldsymbol\delta$ if it lies. Even a clairvoyant Neyman--Pearson detector that knows $\boldsymbol\delta$ in advance, the best any test can do, then catches the lie with probability

\begin{equation}\label{eq:pd}
  P_D = Q\big(Q^{-1}(P_{FA})-\sqrt{\boldsymbol\delta^\top\mathbf{J}\boldsymbol\delta}\big)
\end{equation}

at false-alarm rate $P_{FA}$~\cite{kay1998detection}. A adversary lies along the direction in which $\mathbf{J}$ is weakest, the eigenvector of $\lambda_{\min}(\mathbf{J})$, where
$\boldsymbol\delta^\top\mathbf{J}\boldsymbol\delta=D^2\lambda_{\min}$. Since
$1/\lambda_{\min}=\lambda_{\max}(\mathbf{J}^{-1})\ge\sigma_h^2/2$, every sample with $\sigma_h>D$ admits a lie of size $D$ whose deflection is below 2, which~\eqref{eq:pd} catches with probability at most $Q\big(Q^{-1}(0.01)-\sqrt2\big)=0.18$: it escapes more than 80\% of the time. The 80\% follows from the false-alarm rate. At the 1\,Hz message rate of Remote ID, $P_{FA}=0.01$ already flags an honest UA every 100\,s; at $0.001$ the lie escapes 95\% of the time, and only an unusable $P_{FA}=0.1$, one false alarm every 10\,s, brings the escape down to 45\%. To first order, the argument needs no unbiasedness and holds for every test, since none beats the detector, with $P_T$ unknown. It holds with $\mathbf{J}_{\rm eff}$ for tests invariant to a common power offset. The converse is weak (to first order, $\sigma_h\le D$ guarantees only $P_D\ge0.09$). Hence, ~\eqref{eq:ver} is a necessary condition, not a sufficient one, and \VThree and \VFour are upper bounds on the verifiable flight time. This reading is local. Equation~\eqref{eq:pd} uses the first-order mean $\nabla\mu_j^{\top}\boldsymbol{\delta}$, which is accurate only for lies small relative to the link distances; a 100\,m lie is comparable to $d_3^{\star}$. Without linearization, the mean shift has a closed form, $m_j = b \ln\!\big(d_j(\mathbf{q})/d_j(\mathbf{p})\big)$ in units of $\sigma$, and the clairvoyant detector stays exact with deflection $\lVert\mathbf{m}\rVert$. Curvature raises or lowers this deflection depending on the geometry, so the 0.18 above is a first-order value, not a guarantee. The metrics do not depend on this step: condition~\eqref{eq:ver} alone defines \VThree and \VFour, and the linearization only supports reading them as the time in which a 100\,m lie could be caught.

\label{par:mono} Each heard link adds a positive semidefinite term to $\mathbf{J}$, or to the augmented matrix when $P_T$ is unknown, so adding sites can only lower $\sigma_h$. Two consequences follow. The consortium never does worse than any single operator, and every metric is non-decreasing in $R$. The bound takes a simple form when $N\ge3$ sites surround the UA at a horizontal distance $d_h$ (3-D distance $d$) with equally spaced bearings. Then $\mathbf{J}=b^2(N/2)(d_h^2/d^4)\mathbf{I}$, so $\sigma_h=2d^2/(b\sqrt N\,d_h)$, and with $d_h\approx d$ verification at resolution $D$ requires

\begin{equation}\label{eq:dstar}
  d \le d_N^\star = \frac{D\,b\sqrt{N}}{2}.
\end{equation}

For the reference channel, $d_3^\star\approx$~\ds{mech_dlimit3}~m. The measured channels give
\ds{dstar3_erkek}~m~\cite{ErkekBHEGC22} to \ds{dstar3_ma}~m~\cite{MaDWZXWPZ25}, so ours favors verification. Because a link's information falls with the square of its distance~\eqref{eq:fim}, a more sensitive receiver (larger $R$) adds links that carry little information, and it cannot by itself bring sites within $d_N^\star$.

%Table~\ref{tab:assumptions} lists the assumptions. 

%\begin{table}[t]
%  \centering
%  \caption{Modelling assumptions}
%  \label{tab:assumptions}
%  \small
%  \begin{tabular}{ll}
%    \toprule
%    Assumption & Effect on $V$\\
%    \midrule
%    A1 Verifier knows $\eta$, $\sigma$ (and $P_T$ for \VThree) & optimistic\\
%    A2 Shadowing independent across links & optimistic\\
%    A3 First-order analysis (Prop.~\ref{prop:detect}): lies small against link distances & optimistic (aggregate)\\
%    A4 Altitude known; only horizontal position verified & optimistic\\
%    A5 Omnidirectional receiver at every licensed site, $h=30$~m & optimistic\\
%    A6 Only heard links used; non-detections ignored & pessimistic\\
%    A7 Each sample verified alone, no temporal filtering & pessimistic\\
%    \bottomrule
%  \end{tabular}
%\end{table}
\section{Data and Its Pitfalls}\label{sec:data}

A UA-detection system at the 2025 S\~ao Paulo Grand Prix logged the Remote ID and the DroneID broadcasts it received from 4 to 9 November 2025, mostly on the race weekend. Each record holds a serial number, a timestamp at 1~s resolution, and the positions in the message, without role labels. The logs carry neither signal strength nor the receiver's position, so reception must be modeled. We applied fixed cleaning rules: drop duplicates, placeholders, and invalid altitudes; end a flight after 60~s without messages; and keep samples more than 5~m above ground (Copernicus elevation model~\cite{esa_copdem}) with an implied speed below 40~m/s. The result is \ds{n_sessions} flights from \ds{n_serials} UAs, \ds{desc_total_flight_time_h}~h in total.

Site positions come from the Brazilian regulator ANATEL's public licensing records~\cite {anatel_mosaico}. We collect stations from all generations (2G to 5G) of the three mobile operators around the venue and merge records at each position into \ds{inv_n_sites} sites; no two operators share a position. We label the operators A to C in decreasing order of verifiable time. The extract covers at least \ds{inv_min_sample_distance_to_inventory_edge_m}~m around every UA position, beyond the 1~km within which sites are simulated. The three operators cover the area where the UAs flew very unequally (Figure~\ref{fig:scenario-operators}).

\begin{figure}[t]
  \centering
  \figfile{fig_scenario_operators.png}{\textwidth}
  \caption{Where the UAs flew and where the licensed sites are.}
  \label{fig:scenario-operators}
\end{figure}

Three properties of these logs could bias a verification study that ignores them.
First, \emph{a message carries up to three unlabelled positions}, in fixed order: UA, pilot (or another ground reference), and home point. Taking all of them as the UA measures the ground, not the air, since the UA flies a median \ds{desc_pilot_distance_median_m}~m from its pilot. We keep only UA positions; the others only anchor altitude and are never published. Second, \emph{positions are stepped}: records arrive once per second, but the logged position changes only every \ds{desc_hold_median_s}~s (median) and then jumps by a median of \ds{desc_hold_jump_median_m}~m, because the UA kept moving while the log stood still. A naive kinematic plausibility check would flag the larger jumps as impossible maneuvers, so we measure speed from the time a position was first reported and let each sample count for the time until the next~\eqref{eq:obs}. Third, \emph{one UA dominates}, with \ds{desc_dominant_time_share_pct} of the flight time, so we report each aggregate per flight (the pre-registered unit), pooled per UA and without that UA.
\section{Results}\label{sec:results}

%\subsection{Setup and hypotheses}\label{sec:setup}
We fixed three hypotheses before running the simulations. With $\mathcal{C}$ the consortium and $b^\star$ the best single operator: 
\begin{description}
    \item[\textbf{Hypothesis (H1)}, cooperation], $\mathbb{E}_s[(1-O_k^{b^\star})-(1-O_k^{\mathcal{C}})]>0$ for $k\in\{1,3\}$; 
    \item[\textbf{Hypothesis (H2)}, gap], $\mathbb{E}_s[O_1^{\mathcal{C}}-V_3^{\mathcal{C}}]>0.10$;
    \item[\textbf{Hypothesis (H3)}, ranking], $\mathbb{E}_s[V_3^{\mathcal{C}}-V_3^{o}]>0$ for every operator $o$.
\end{description}

Flight metrics are averaged over 20 shadowing seeds. Flights of the same UA are not independent, so 95\% confidence intervals come from a cluster bootstrap that resamples UAs \cite{field2007bootstrapping}. A hypothesis is supported if the lower confidence bound exceeds its margin; H1 also requires a Holm-adjusted paired Wilcoxon $p<0.05$ across ranges. The consortium never does worse than any operator, so H1 and H3 hold in direction by construction, and their tests measure the \emph{size} of the gain; for the same reason, all metrics are non-decreasing in $R$.

Unless stated otherwise, we report flight means for the consortium at $D=100$~m and a reference range $R=200$~m. Since we have never measured Remote ID reception at a cell site, we cannot derive $R$ physically. We take the largest range at which the extract is complete, show the sweep in the figures, and examine longer ranges, which is exploratory.

\subsection{Finding 1: hearing is not verifying (H2)}\label{sec:res-gap}
The consortium hears the UA during \ds{obs_k1_consortium_R200_pct} of the flight time, yet the position is verifiable in only \ds{V3_D100_consortium_R200_pct} of it (\VThree, 95\% CI \ds{V3_D100_consortium_R200_cilo}--\ds{V3_D100_consortium_R200_cihi}), and in \ds{V4_D100_consortium_R200_pct} if the transmit power is unknown (Figure~\ref{fig:gap}). The per-flight gap, \ds{h2_V3_mean_gap} (CI \ds{h2_V3_ci_lo}--\ds{h2_V3_ci_hi}), exceeds the pre-registered margin, so H2 is supported. The gap does not depend on how flight time is aggregated (Table~\ref{tab:f1}). One UA holds \ds{desc_dominant_time_share_pct} of the flight time and is verifiable during \ds{desc_dominant_v3_pct} of it; without it, \VThree\ falls to \ds{desc_v3_leave_dominant_out_pct}, and \ds{desc_n_drones_v3_below_0_5} of the \ds{n_serials} UAs are verifiable for less than half of their flight time.

\label{sec:res-robust}The gap also survives every pre-registered variant (Table~\ref{tab:f1}, right). It widens under stronger shadowing ($\sigma=8$~dB), because shadowing degrades localization more than detection; since the channel acts only through $b$, this variant ($b=\ds{b_sigma8}$) also stands for the channel measured by Erkek et al.\ ($b=\ds{b_erkek}$)~\cite{ErkekBHEGC22}.

\begin{table}[h!]
  \centering
  \caption{Hearing is not verifying under every aggregation and variant.}
  \label{tab:f1}
  \small\setlength{\tabcolsep}{4pt}
  \begin{tabular}{lccc@{\hspace{12pt}}lc}
    \toprule
    Aggregation & Heard & \VThree & Gap & Variant & Gap\\
    \midrule
    Mean per flight (H2) & \ds{obs_k1_consortium_R200} & \ds{V3_D100_consortium_R200} & \ds{h2_V3_mean_gap} (\ds{h2_V3_ci_lo}--\ds{h2_V3_ci_hi})
      & Single-row groups excluded & \ds{h2S_group1_gap}\\
    Pooled over time & \ds{desc_heard_pooled_consortium_R200} & \ds{desc_v3_pooled_consortium_R200} & \ds{desc_gap_pooled_consortium_R200}
      & No ground anchor & \ds{h2S_anchor_gap}\\
    Mean per UA & \ds{desc_heard_per_drone_mean_consortium_R200} & \ds{desc_v3_per_drone_mean_consortium_R200} & \ds{desc_gap_per_drone_mean_consortium_R200}
      & Terrain-model altitude & \ds{h2S_agldem_gap}\\
    Without dominant UA & \ds{desc_heard_leave_dominant_out} & \ds{desc_v3_leave_dominant_out} & \ds{desc_gap_leave_dominant_out}
      & $\sigma=8$~dB ($b=\ds{b_sigma8}$) & \ds{h2S_sigma8_gap}\\
    \bottomrule
    \multicolumn{6}{l}{consortium, $R=200$~m, $D=100$~m}
  \end{tabular}
\end{table}

\begin{figure}[t]
  \centering
  \figfile{fig_verifiability_gap_c1_generic.pdf}{\textwidth}
  \caption{Hearing is not verifying.}
  \label{fig:gap}
\end{figure}

\subsection{Finding 2: no single operator suffices (H1, H3)}\label{sec:res-coop}
Three sites hearing the UA are necessary but not sufficient for verification (Figure~\ref{fig:obs}). \opB\ has three sites hearing the UA during \ds{obs_k3_opB_R200_pct} of the flight time, yet verifies its position in only \ds{V3_D100_opB_R200_pct}: its sites hear the UA but do not surround it. \opC\ never verifies at any simulated range (maximum \ds{V3_D100_opC_maxR}), and the best single operator, \opA, verifies \ds{V3_D100_opA_R200_pct}, against \ds{V3_D100_consortium_R200_pct} for the consortium. At $R=100$~m, cooperation reduces the time without an observing site by \ds{h1_k1_R100} and the time with fewer than three by \ds{h1_k3_R100} (H1), and the consortium ranks above every operator in \VThree\ in \ds{h3_holds} of \ds{h3_cells} tested cells (H3). 

\begin{figure}[h!]
  \centering
  \figfile{fig_observability_c1_generic.pdf}{\textwidth}
  \caption{No operator suffices alone.}
  \label{fig:obs}
\end{figure}

\subsection{Finding 3: geometry, not sensitivity (exploratory)}\label{sec:res-mechanism}

Extending the implied range from 200~m to 1~km increases the consortium's verifiable time from \ds{V3_D100_consortium_R200} to \ds{mech_R1000_v3_lo_mean_consortium} (Figure~\ref{fig:gap}), narrowing the gap in Finding~1, but only for flights that already have nearby sites. This is a lower bound, since sites beyond $r_{\max}$ are not simulated. Recomputing every sample as if every site of the extract heard the UA, which can only raise \VThree and also bounds any verifier that uses silences, gives at most \ds{mech_R1000_v3_hi_mean_consortium} for the consortium, \ds{mech_R1000_v3_hi_mean_opA} for \opA\ and \ds{mech_R1000_v3_hi_mean_opB} for \opB. At the same time, \opC\ stays at \ds{mech_R1000_v3_hi_max_opC} in every flight: the truncation does not hide verification.

Three sites in symmetric geometry must lie within $d^\star_3\approx$~\ds{mech_dlimit3}~m, and $N$ sites within $d^\star_N\propto\sqrt N$. Per flight, \VThree\ falls as the third-nearest site moves away (Figure~\ref{fig:mechanism}; Spearman $\rho=$~\ds{mech_rho_d3_consortium} for the consortium, \ds{mech_rho_d3_opA} for \opA). At $R=1$~km, even under the optimistic bound, no flight whose third-nearest site lies beyond \ds{mech_R1000_max_d3_verifiable_all}~m is verifiable for half of its time, in any scenario. A longer range adds sites, but distant ones carry little information~\eqref{eq:fim}, so it helps only where several sites already surround the UA. \opC's sites are far from every flight (Figure~\ref{fig:mechanism}d), and it verifies none at any range.

A purely geometric prediction (links within $R$, no shadowing) reproduces the simulated \VThree\ per flight (Spearman $\rho=$~\ds{mech_rho_geo_consortium} for the consortium, \ds{mech_rho_geo_opA} for \opA; per-flight comparison in the artifact). The \ds{mech_close_unverifiable} consortium flights with three nearby sites that are rarely verifiable also have a geometric prediction of zero: their sites are clustered or aligned.

Per 100~m cell, the cells in which the position is rarely verifiable ($V_3<0.1$) hold \ds{map_blind_share_consortium} of the flight time for the consortium and \ds{map_blind_share_opA} for \opA. They concentrate east of the venue, where few sites are licensed (Figure~\ref{fig:scenario-operators}). Since the extract reaches well beyond every UA position, this blind zone is a property of the deployed infrastructure, not of the extract, and it marks where additional receivers would matter most.

\begin{figure}[h!]
  \centering
  \figfile{fig_mechanism.pdf}{\textwidth}
  \caption{Geometry, not sensitivity.}
  \label{fig:mechanism}
\end{figure}
\section{Discussion and Limitations}\label{sec:discussion}

Every reception is modeled, but the conclusions depend on a few radio details. The channel acts only through $b$ (Eq.~\eqref{eq:heard}). The model also favors the verifier. It knows $b$ and, for \VThree, the transmit power. Every licensed site carries a receiver, and only the horizontal position is checked. Where the bound fails, no signal-strength verifier succeeds, to first order. Two choices work the other way: we ignore what a non-detection reveals, and we check each sample on its own. A UA declared next to a site that does not hear it is suspect. Whether a site hears is a function of its RSS. Hence, a verifier that also uses silences cannot know more than one that receives the RSS of every site. Section~5.3 bounds that case at 0.91 for the consortium, 0.78 for Operator~A, 0.23 for Operator~B and 0.00 for Operator~C: silences can raise the verifiable time, but they leave no single operator sufficient. The positive fractions are therefore ceilings for per-sample verifiers that use the links they hear. The step from the bound to an escaping lie is a first-order argument. The reported fractions do not depend on it.

A verifier could pool the samples of a flight. What it gains depends on how far the UA moves, not on how many messages it sends: while the UA hovers, its links keep the same shadowing, and repeated messages add no information. Under the exponential decorrelation model of \cite{gudmundson1991correlation}, with decorrelation distance $X_c$, a lie held along a path of length $L$ carries the information of about $M = 1 + L/(2X_c)$ independent samples, so the verification radius grows to $d_N^\star\sqrt{M}$~\eqref{eq:dstar}. The UAs in our logs move about 100\,m per minute. Over one minute, $X_c = 10$\,m would widen $d_3^\star$ from 138\,m to about 330\,m, and $X_c = 100$\,m only to about 170\,m; flights beyond 427\,m would need $M \approx 10$.
No measurement of $X_c$ exists for these links, so the per-sample fractions remain
the reference.

The site map is public, so an adversary can do more than lie along the weakest direction: it can fly where the bound fails, such as the blind zone east of the venue, or lower its power so that fewer sites hear it. The verifier, however, computes $\sigma_h$ as well, from the declared position, the sites that hear it and the site map. Where $\sigma_h > D$, the UA is unverifiable, not verified. The blind zone thus becomes a requirement for the airspace rules of the event, which could confine authorized operations to where $\sigma_h \le D$ and flag the rest, at the cost of more false alarms.

We study one event in one city. The method needs only the licensed site list and the logged tracks, so it transfers to any venue; the fractions do not. Because \VThree follows the distance to the third-nearest site (Figure~\ref{fig:mechanism}), venues with fewer licensed sites around the airspace would likely verify less. Timing-based verification \cite{moskowitz2026crowd} escapes the RSS bound but not the geometry: it also needs synchronized receivers around the UA, so it changes the channel term, not the need for several sites close by.

We draw shadowing independently per link (Eq.~\eqref{eq:mean}). An obstruction near the UA attenuates all its links, removing information and lowering \VThree. Lastly, we take the logged positions as the honest baseline. Between updates, they lag the UA by a median of 29~m, small compared to $d_3^\star$.

\section{Conclusion}\label{sec:conclusion}

Remote ID tells everyone where a UA says it is, and DRIP who said it; neither tells whether it is true.

%At a mass event, the licensed cell sites around the venue hear the UAs during \ds{obs_k1_consortium_R200_pct} of the flight time but could verify them in at most \ds{V3_D100_consortium_R200_pct}; 

In our simulation, receivers at licensed cell sites around the venue would hear the UAs during \ds{obs_k1_consortium_R200_pct} of the flight time. However, the necessary condition for verification holds during only \ds{V3_D100_consortium_R200_pct} of it on average. No operator suffices alone; and beyond \ds{mech_R1000_max_d3_verifiable_all}~m from the third-nearest site, no flight is verifiable for even half of its time, even if every site heard it. Position checks from receivers at existing sites therefore need operators to pool their sites, and to add receivers where the sites leave gaps. Future work will measure the two quantities our conclusions rest on, $b$ and the decorrelation of shadowing $X_c$ of shadowing, with receivers at a few sites during a future event.

\IfFileExists{sbc.bst}{\bibliographystyle{sbc}}{\bibliographystyle{plain}}
\bibliography{sbc-template}
\end{document}